\documentclass[lettersize,journal]{IEEEtran}
\usepackage{amsmath,amsfonts}
\usepackage{algorithmic}
\usepackage{algorithm}
\usepackage{array}
\usepackage[caption=false,font=normalsize,labelfont=sf,textfont=sf]{subfig}
\usepackage{textcomp}
\usepackage{stfloats}
\usepackage{url}
\usepackage{verbatim}
\usepackage{graphicx}
\usepackage{cite}
\usepackage{hyperref}
\usepackage{xcolor}

\begin{document}

\title{Influence of AlN Buffer Layer Texture\\ on NbN and NbTiN Thin Films}

\author{Hudson T. Horne, D. Scott Holmes,~\IEEEmembership{Senior Member,~IEEE,} and Daniel F. Santavicca
        % <-this % stops a space

\thanks{© 2026 IEEE. Personal use of this material is permitted. 

This work was supported by the National Science Foundation through award ECCS-2117007 and by DEVCOM under the Foundations of Superconducting Digital Logic (FDSL): ColdPhase project, grant number W911NF2410317.

Hudson T. Horne and Daniel F. Santavicca are with the Department of Physics and Astronomy at the University of North Florida, Jacksonville, Florida 32224 USA (e-mail: daniel.santavicca@unf.edu). D. Scott Holmes is a consultant in Hyattsville, Maryland 20782 USA.}}% <-this % stops a space



\maketitle

\begin{abstract}
Aluminum nitride (AlN) buffer layers are used to enhance the superconducting properties of niobium nitride (NbN) and niobium titanium nitride (NbTiN) thin films, with this improvement often attributed to the close lattice match between the (002) plane of wurtzite AlN and the (111) plane of the face-centered cubic superconducting nitrides. In this work, AlN films were deposited on oxidized silicon substrates by reactive DC magnetron sputtering, and their dominant texture was changed between (100), (002), and (101) by varying the nitrogen-to-argon gas flow ratio and substrate temperature. NbN and NbTiN films with thicknesses of 10 nm and 120 nm were then deposited without substrate heating on AlN buffer layers with either dominant (002) or (101) texture, as well as directly on oxidized silicon. For 10 nm films, the AlN buffer layer increased the superconducting critical temperature by approximately 2.1 K for NbN and 1.4 K for NbTiN, while the effect was much smaller for 120 nm films. Similar improvements were observed for both AlN textures despite their substantially different lattice matching. These results suggest that, for low-temperature deposition, the benefit of an AlN buffer layer does not arise primarily from lattice matching. Instead, the results are consistent with the buffer layer acting as a barrier that suppresses interfacial reactions between the superconducting film and the underlying amorphous silicon dioxide.
\end{abstract}

\begin{IEEEkeywords}
Buffer layers, film texture, aluminum nitride, niobium nitride, niobium titanium nitride
\end{IEEEkeywords}

\section{Introduction}

Previous studies of aluminum nitride (AlN) buffer layers for superconducting niobium nitride (NbN) and niobium titanium nitride (NbTiN) films have attributed the increased superconducting critical temperature ($T_C$) obtained with an AlN buffer layer to the close lattice match between the (111) plane of face-centered cubic (fcc) NbN and NbTiN and the (002) plane of wurtzite AlN \cite{shiino,rhazi2021,Horne2024,Wei,Schmidt,Yang,Kobayashi}. Specifically, with a typical lattice constant $a$ in the range of $4.35$ -- $4.40$ \AA, the (111) plane of fcc NbN and NbTiN forms an equilateral triangular net with an atomic separation of $a/\sqrt{2} = 3.08$ -- $3.11$ \AA. The (002) plane of AlN forms an equilateral triangular net with a nearest-neighbor distance equal to the lattice constants $a = b = 3.11$ \AA{}. (The out-of-plane lattice constant is $c = 4.98$ \AA.) The two crystal planes have the same structure with a dimensional mismatch of approximately 1\% or less. No other low-index AlN crystal plane provides a comparable lattice match. 

In previous work on NbN films deposited via reactive sputtering onto oxidized silicon substrates, we found that the use of a sputtered AlN buffer layer produced both a higher superconducting critical temperature ($T_C$) and a higher normal-state resistivity compared to films without a buffer layer, and these effects became more pronounced as the NbN film became thinner \cite{Horne2024}. Subsequent x-ray diffraction (XRD) characterization determined that the AlN buffer layers used in that work had dominant (101) texture. In the present work, we seek to better understand the role of AlN film texture on its performance as a buffer layer for both NbN and NbTiN thin films in the polycrystalline regime. To do this, we first determine how to control the AlN film texture by varying the sputter deposition parameters, and then we characterize the properties of NbN and NbTiN films of different thicknesses deposited on AlN films with different texturing.

\section{Aluminum Nitride Deposition and Characterization}

Films were deposited in a Lesker PRO Line PVD 75 system configured with three 3" diameter sputter targets in a confocal sputter-up configuration. The target-sample distance is approximately $12$ cm, and the sample stage was rotated at either 5 or 10 rpm during deposition. Sample heating was achieved with a quartz lamp heater behind the stage. The temperature reading was calibrated by comparing a thermocouple mounted on the sample stage to one mounted off the sample stage as the lamp was slowly heated, and the thermocouple on the sample stage was subsequently removed to enable stage rotation during depositions. The chamber is pumped by a turbomolecular pump with an oil-free backing pump. Substrates were cleaned via three minutes of sonication in acetone, three minutes of sonication in isopropanol, then blowing dry with nitrogen gas. After mounting the substrates in the deposition system, it was pumped down to $\leq 5 \times 10^{-7}$ torr ($7 \times 10^{-5}$ Pa) before beginning a deposition process. No oxide removal was performed on the substrate prior to deposition. 

AlN films were deposited via reactive DC magnetron sputtering. The chamber pressure was held at 3.0 mTorr (0.40 Pa), the sputter power was 200 W, and the ratio of the nitrogen gas flow rate to the argon gas flow rate (N$_2$/Ar) was varied, with each gas controlled by a separate mass flow controller. An initial set of eight AlN depositions was performed on silicon substrates with a native oxide. The depositions used N$_2$/Ar gas flow ratios of 0.30, 0.40, 0.50, and 4.0, and for each gas flow ratio one film was deposited without substrate heating and another was deposited with the substrate heated to 200 $^\circ$C. All eight depositions used a deposition time of 7,200 s. The gas flow ratio of 0.30 was the same ratio used in our previous work \cite{Horne2024}, and the choice to include the much higher ratio of 4.0 was motivated by earlier work that produced strongly (002)-textured AlN without substrate heating \cite{Perez}. 

All eight AlN films were verified to be electrically insulating. The films were optically characterized between 382 nm and 890 nm using a JA Woollam Alpha-SE spectroscopic ellipsometer. The ellipsometer data are well-described by a Cauchy dispersion relation:
\begin{equation}
n(\lambda) = A + \frac{B}{\lambda^2} + \frac{C}{\lambda^4}   \end{equation}

\noindent Fitting to this relation, with $\lambda$ expressed in units of $\mu$m and assuming negligible losses ($k = 0$), produced the best-fit coefficient values listed in Table \ref{tab:table1}. All the films had relatively similar results for $n(\lambda)$, varying between 1.99 to 2.02 at $\lambda = 382$ nm to between 1.90 and 1.95 at $\lambda = 890$ nm. These $n(\lambda)$ values are similar to previously reported values for reactively-sputtered AlN \cite{Dimitrova}. 

\begin{figure}[h]
\centering
\includegraphics[width=8.8cm]{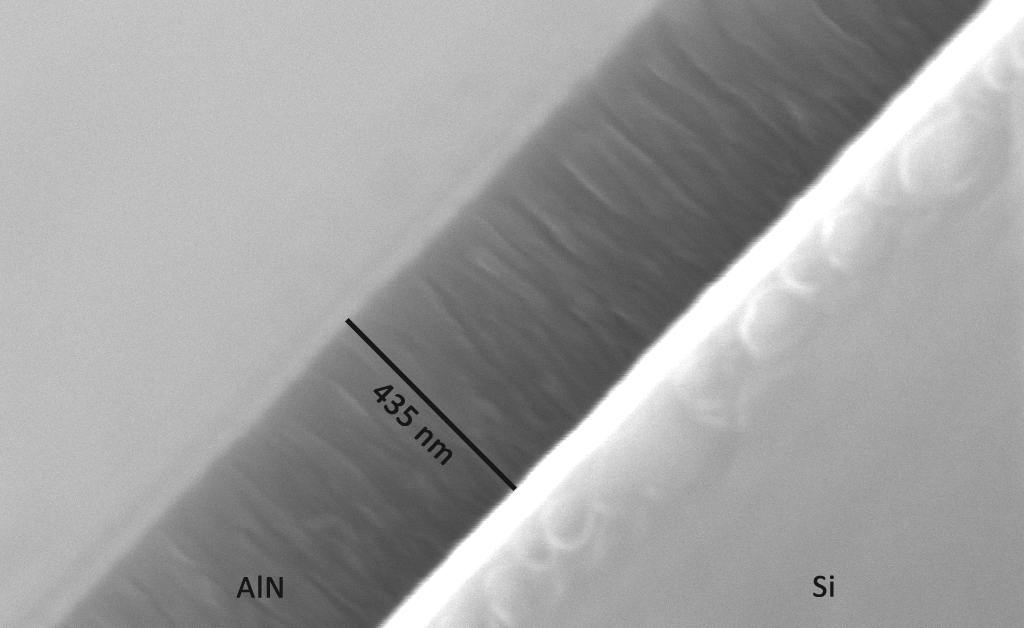}
\caption{\label{fig:AlN_SEM} SEM image of a cross section of the AlN film deposited onto an unheated silicon substrate for $7{,}200$ s with a N$_2$/Ar ratio of 0.30.}
\end{figure}

The ellipsometer data were also used to determine the film thickness, with the resulting values listed in Table \ref{tab:table1}. As a check of these thickness values, two samples were scribed and snapped, and their cross section was imaged in a scanning electron microscope (SEM). Prior to scribing, the top of each sample was covered in a protective layer of photoresist. Then the back side of the sample was scribed and the room-temperature sample was snapped along the scribe line. Before imaging, the protective photoresist was removed using acetone followed by isopropanol. As an example, an SEM image showing the cross-section of one sample is shown in Fig. \ref{fig:AlN_SEM}. In each case, the thickness determined via SEM was consistent with the thickness determined via ellipsometry within the uncertainty of the SEM measurement, which is approximately $\pm 10$ nm.      

\begin{table}[!t]
\caption{Comparison of AlN film thickness and Cauchy coefficients A, B, and C determined from spectroscopic ellipsometry.\label{tab:table1}}
\centering
\begin{tabular}{cccccc}
\hline
N$_2$/Ar& Substrate & Film &  \multicolumn{3}{c}{Cauchy coefficients}\\
ratio & temp. & thickness & A & B ($\mu$m$^2$) & C ($\mu$m$^4$)\\
\hline
0.30 & unheated & 435 nm & 1.926 & 0.00758 & 0.0007601 \\
0.30 & 200 $^{\circ}$C & 569 nm &  1.930 & 0.00946 & 0.0005919 \\
0.40 & unheated & 344 nm & 1.909 & 0.00913 & 0.0006835 \\
0.40 & 200 $^{\circ}$C & 384 nm & 1.920 & 0.01752 & -0.0004095 \\
0.50 & unheated & 337 nm & 1.912 & 0.00891 & 0.0006489 \\
0.50 & 200 $^{\circ}$C & 340 nm & 1.882 & 0.01913 & -0.0003907 \\
4.0 & unheated & 283 nm & 1.931 & 0.01517 & -0.0001803 \\
4.0 & 200 $^{\circ}$C & 286 nm & 1.923 & 0.01213 & 0.0006725 \\
\hline
\end{tabular}
\end{table}

\begin{figure}[h]
\centering
\includegraphics[width=8.8cm]{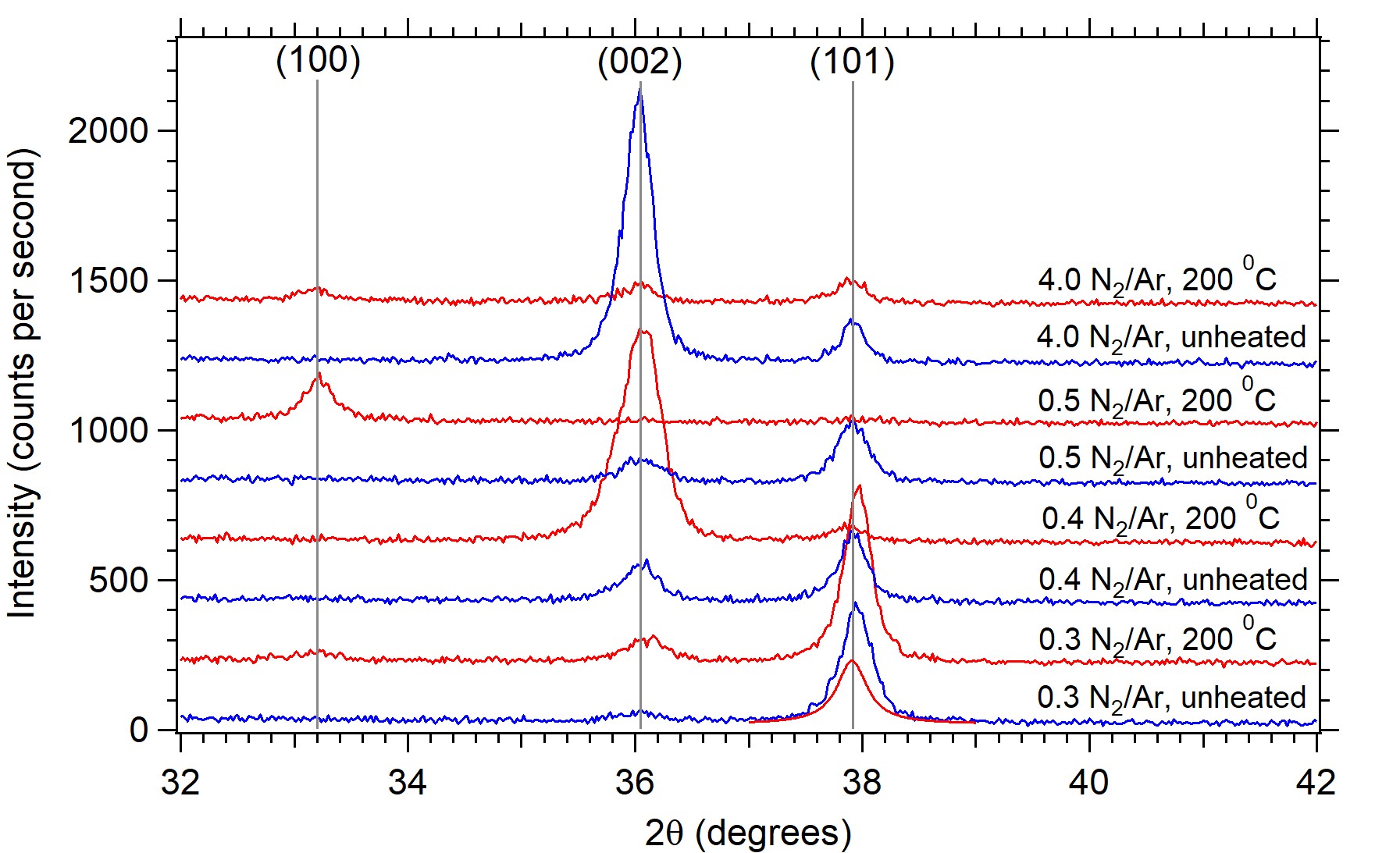}
\caption{\label{fig:AlN_XRD} XRD scans of AlN films measured in the Bragg-Brentano geometry. Scans have been successively offset on the y-axis by 200 counts per second for clarity. Vertical lines indicate the predicted peak locations associated with the (100), (002), and (101) planes of wurtzite AlN.}
\end{figure}

The eight AlN films were also characterized via x-ray diffraction (XRD) using a Shimadzu XRD 6100, which uses a Cu K$_\alpha$ source and operates in the Bragg-Brentano geometry. The results are shown in Fig. \ref{fig:AlN_XRD}. The texture coefficient for each ($hkl$) plane was calculated by taking the ratio of the measured peak intensity (relative to the background) to the predicted relative peak intensity for a randomly-oriented powder sample, and then normalizing this by the average of these ratios for all three planes for that sample \cite{Birkholz}. We used the three peaks associated with the (100), (002), and (101) crystal planes, as seen in Fig. \ref{fig:AlN_XRD}, where the peak intensity was assigned a value of zero if no peak was discernible above the background. (In four-index notation, these are the (10\={1}0), (0002), and (10\={1}1) planes, respectively.) The predicted relative peak intensities for a randomly-oriented wurtzite AlN powder were obtained from the Materials Project database using the calculated crystal structure mp-661 \cite{MaterialsProject}. The texture coefficient values are given in Table \ref{tab:table2}. If a texture coefficient greater than 2 is taken to indicate strong texturing, we see that, by changing the substrate temperature and the N$_2$/Ar gas flow ratio, we are able to produce films that are strongly (100)-textured, strongly (002)-textured, or strongly (101)-textured. Further increasing the degree of texturing may be possible using an advanced technique such as HiPIMS with synchronized substrate biasing \cite{Patidar}. 

The average crystallite size for each sample was estimated from the width of the peak associated with the dominant film texture. First the full-width at half-maximum (FWHM) of the measured peak, $\beta_{exp}$, was determined. Then the intrinsic sample broadening $\beta_S$ was found by correcting for the instrumental broadening $\beta_{inst}$, determined by measuring a silicon powder reference, using $\beta_S = \sqrt{\beta_{exp}^2-\beta_{inst}^2}$. This value, expressed in radians, is then used in the Scherrer equation, $L_V = K \lambda / (\beta_S \cos{(\theta))}$, to find $L_V$, the volume-weighted average crystallite size in the direction perpendicular to the diffracting \((hkl)\) planes. Here $\lambda = 1.542$ \AA{} is the wavelength of the Cu K$_\alpha$ source (a weighted average of the K$_{\alpha 1}$ and K$_{\alpha 2}$ wavelengths), $\theta$ is half the $2\theta$ peak angle, and $K$ is a unitless shape constant, which for simplicity was taken to be 0.94 for spherical crystallites. The resulting values for the average crystallite size $L_V$ are given in Table \ref{tab:table2}.

\begin{table}[!t]
\caption{Comparison of AlN film texture coefficient values and average crystallite sizes determined via x-ray diffraction.\label{tab:table2}}
\centering
\begin{tabular}{cccccc}
\hline
N$_2$/Ar& Substrate & (100) & (002) & (101) & Average\\
ratio & temp. & texture & texture & texture & crystallite\\
 & & coef. & coef. & coef. & size\\
\hline
0.30 & unheated & 0 & 0.298 & 2.70 & 37 nm\\
0.30 & 200 $^{\circ}$C & 0.105 & 0.482 & 2.41 & 46 nm \\
0.40 & unheated & 0 & 1.34 & 1.66 & 46 nm \\
0.40 & 200 $^{\circ}$C & 0 & 2.88 & 0.124 & 23 nm \\
0.50 & unheated & 0 & 1.08 & 1.92 & 35 nm\\
0.50 & 200 $^{\circ}$C & 2.68 & 0 & 0.318 & 43 nm \\
4.0 & unheated & 0 & 2.72 & 0.277 & 43 nm\\
4.0 & 200 $^{\circ}$C & 0.512 & 1.33 & 1.16 & 42 nm \\
\hline
\end{tabular}
\end{table}

\begin{figure}[h]
\centering
\includegraphics[width=8.8cm]{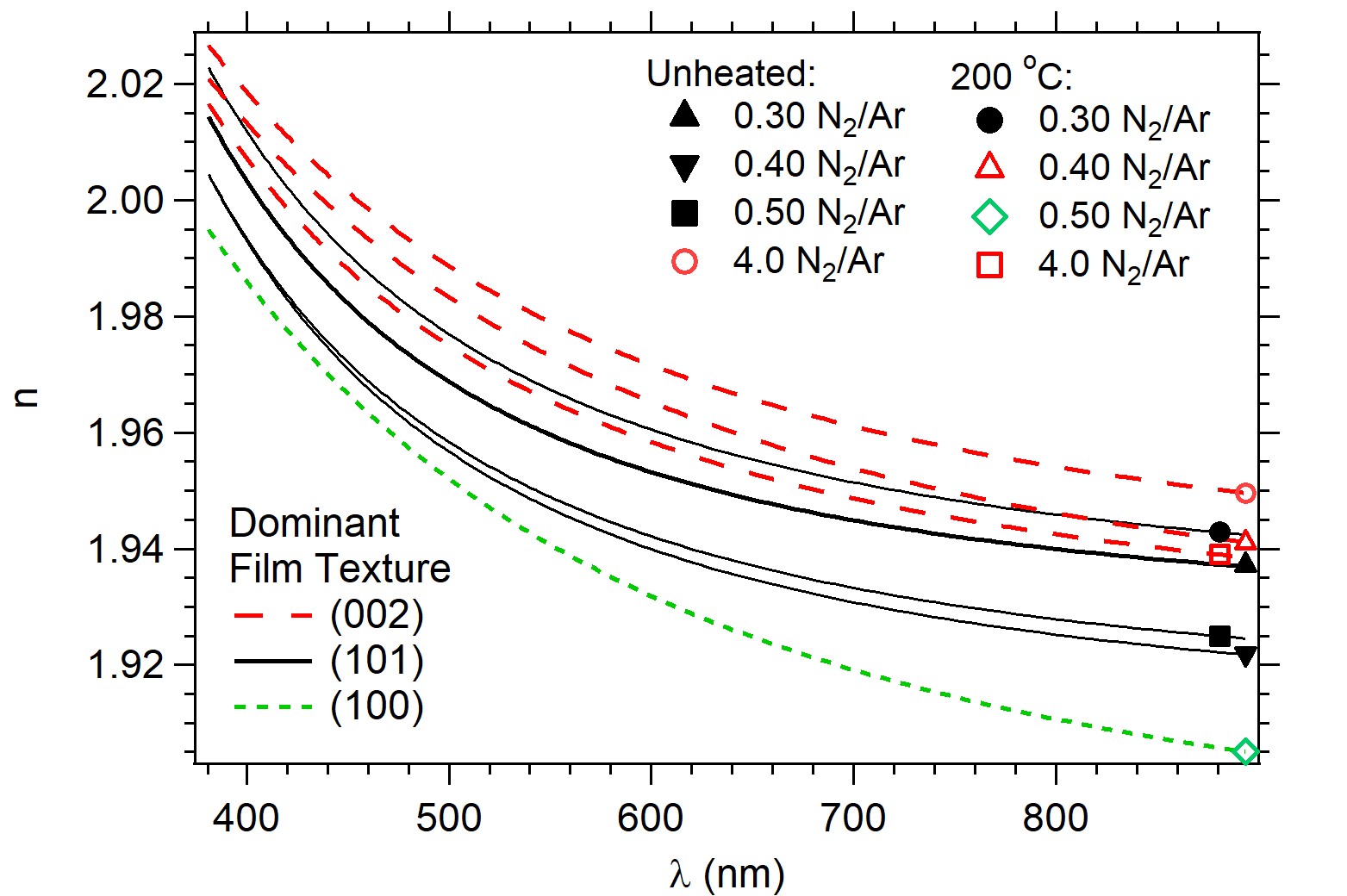}
\caption{\label{fig:N_vs_Lambda} $n(\lambda)$ for AlN films determined from Cauchy fits to ellipsometry data. The line type indicates the dominant film texture based on the XRD results.}
\end{figure}

We see no apparent correlation between the film optical properties and the N$_2$/Ar gas flow ratio or the substrate temperature, but a potential correlation is observed between the optical properties and the film texture. To illustrate this, $n(\lambda)$ is plotted for all eight films in Fig. \ref{fig:N_vs_Lambda}, in which the largest texture coefficient value is indicated by the line type. We observe an increasing trend in $n$ from (100) texture to (101) texture to (002) texture. We note that the lowest $n$ associated with (002) texture comes from the sample with an N$_2$/Ar ratio of 4.0 deposited at a substrate temperature of $200$ $^{\circ}$C, whose (002) texture coefficient of 1.33 is only marginally higher than its (101) texture coefficient of 1.16. Previous work on reactively-sputtered AlN films observed a higher degree of (002) texturing being associated with a larger $n$ and a higher film density \cite{Ababneh}.  

\section{Aluminum Nitride as a Buffer Layer}

To study the effectiveness of AlN as a buffer layer, we deposited a set of NbN and NbTiN thin films both with and without AlN buffer layers. These depositions were performed on silicon wafers with a $280$ nm thick thermal oxide, where the thick oxide ensured that the substrate did not affect the measured electrical properties. To assess whether (002)-texturing of the AlN buffer layer produces higher-quality superconducting films, we deposited AlN onto unheated substrates at a 4.0 N$_2$/Ar ratio\textemdash producing films with a dominant (002) texture\textemdash and at a 0.30 N$_2$/Ar gas flow ratio\textemdash producing films with dominant (101) texture. For these samples, the deposition time was chosen to produce a 50 nm thick AlN film based on the previously-determined deposition rate. X-ray diffraction confirmed that the dominant film texture remained the same when the thickness was reduced to 50 nm.

The (101) plane of AlN has a primitive two-dimensional surface net with lattice parameters $a = 3.11$ \AA{} and $\sqrt{a^2+c^2}=5.87$ \AA{} with a relative angle of $74.6^{\circ}$. While the first lattice parameter is well matched to the (111) plane of NbN and NbTiN, there is no good match between either the spacing or the angle associated with the other lattice parameter, nor is there a strong potential match if one considers coincidence site lattices. Thus we conclude that strongly (101)-textured AlN is a poorly-lattice-matched AlN buffer layer.     

NbN and NbTiN depositions were performed in the same deposition system as the AlN, without breaking vacuum between depositing the two materials. NbN was deposited from a 3" Nb target, while NbTiN was deposited from a 3" niobium-titanium alloy target with a 20\% weight concentration of titanium (33\% atomic concentration). Energy-dispersive x-ray spectroscopy was used to confirm both the manufacturer's specified target stoichiometry and that the NbTiN films produced from this target had the same ratio of niobium to titanium, i.e. Nb$_{1-x}$Ti$_x$N with $x = 0.33$. 

The NbN and NbTiN films were deposited using reactive high-power impulse magnetron sputtering (HiPIMS) using a time average power of 250 W at a chamber pressure of 3.0 mTorr (0.40 Pa) and an N$_2$/Ar gas flow ratio of 0.20. The main negative voltage pulse has a duration of 100 $\mu$s and is followed by a $+50$ V kick pulse with a duration of $50$ $\mu$s, and the pulse rate is $1$ kHz. The 0.20 N$_2$/Ar gas flow ratio was previously determined to produce the highest superconducting critical temperature ($T_C$) for both materials with these deposition parameters \cite{Horne2024,HorneThesis}. The resulting films are all preferentially (111)-textured. For each superconducting material and each buffer layer combination, we deposited two different superconducting film thicknesses, 10 nm and 120 nm, in order to characterize films in both the very thin and relatively thick regimes.

A list of the different samples produced and their measured electrical properties is presented in Table \ref{tab:table3}. All resistance data were measured with a lock-in amplifier using a $1$ $\mu$A rms excitation current. The specified $T_C$ values are the midpoint of the superconducting transition, defined as the temperature at which the sample resistance is half its value at $18$ K. The residual resistance ratio (RRR) is taken as the ratio of the resistance at room temperature to its value at $18$ K. The room-temperature sheet resistance values were determined on a $1$ cm $\times$ $1$ cm chip using a linear four-point probe with probe pitch of $1.27$ mm and an appropriate finite-sample-size correction factor \cite{Smits}. 

\begin{table}[!t]
\caption{Comparison of $T_C$, room temperature sheet resistance ($R_{sq}$), and residual resistance ratio (RRR) of 10 nm and 120 nm thick NbN and NbTiN films with different buffer layers.\label{tab:table3}}
\centering
\begin{tabular}{cccccc}
\hline
film & thickness & AlN buffer & $T_C$  & $R_{sq}$ & RRR\\
\hline
NbN & 10 nm & none & 9.36 K & 281 $\Omega$/sq & 0.83  \\
NbN & 10 nm & 0.30 N$_2$/Ar & 11.42 K & 346 $\Omega$/sq & 0.81  \\
NbN & 10 nm & 4.0 N$_2$/Ar & 11.45 K & 323 $\Omega$/sq & 0.83 \\
NbN & 120 nm & none & 13.89 K & 13.0 $\Omega$/sq & 0.98 \\
NbN & 120 nm & 0.30 N$_2$/Ar & 14.15 K & 12.4 $\Omega$/sq & 1.01  \\
NbN & 120 nm & 4.0 N$_2$/Ar & 14.09 K & 12.6 $\Omega$/sq & 1.00 \\

NbTiN & 10 nm & none & 10.74 K & 194 $\Omega$/sq & 0.93 \\
NbTiN & 10 nm & 0.30 N$_2$/Ar & 12.10 K & 335 $\Omega$/sq & 0.89 \\
NbTiN & 10 nm & 4.0 N$_2$/Ar & 12.12 K & 306 $\Omega$/sq & 0.92  \\
NbTiN & 120 nm & none & 14.05 K & 13.0 $\Omega$/sq & 0.90  \\
NbTiN & 120 nm & 0.30 N$_2$/Ar & 13.81 K & 12.1 $\Omega$/sq & 1.04 \\
NbTiN & 120 nm & 4.0 N$_2$/Ar & 13.77 K & 12.4 $\Omega$/sq & 1.18 \\
\hline
\end{tabular}
\end{table}

For the $120$ nm thick NbN and NbTiN films, we see similar electrical properties with the differently-textured AlN buffer layers and with no buffer layer\textemdash all have a room-temperature sheet resistance between $12$ and $13$ $\Omega$/sq, an RRR close to 1, and a $T_C$ close to $14$ K. For the $10$ nm thick NbN and NbTiN films, however, we see a much more significant difference between films with and without an AlN buffer layer. The use of the buffer layer correlates with an increase in $T_C$ of approximately $2.1$ K in the NbN films and approximately $1.4$ K in the NbTiN films. 

Additionally, the use of a buffer layer is associated with an approximately $20 \%$ increase in the room-temperature sheet resistance of the NbN films and an approximately $60$--$70\%$ increase in the room-temperature sheet resistance of the NbTiN films. For the 10 nm thick films, the most pronounced difference is between films with and without a buffer layer. The differences between films with differently-textured AlN buffer layers are comparatively modest, with very similar $T_C$ values and a slightly higher sheet resistance for samples with the (101)-textured AlN buffer layer as compared to those with the (002)-textured AlN buffer layer. Interestingly, while the use of a buffer layer is associated with a clear increase in the sheet resistance, the RRR remains relatively constant. 
%This is not typical for metallic films, as an increased sheet resistance is usually correlated with an increase in temperature-independent impurity scattering, would reduces the RRR.     

To better understand the change in sheet resistance, atomic force microscopy (AFM) was performed on several films. This was done using a Shimadzu SPM-9700 operated in tapping mode with a NanoWorld NCHR silicon probe. The scan rate was 2 Hz, the scan area was 1 $\mu$m $\times$ 1 $\mu$m, and there were 512 lines per scan. Two 50 nm thick AlN films were characterized, one deposited with a 0.30 N$_2$/Ar gas flow ratio and the other deposited with a 4.0 N$_2$/Ar gas flow ratio, both on an unheated thermally oxidized silicon substrate. The surface profiles were similar, with both films showing an rms surface roughness between 0.8 and 0.9 nm. In comparison, the thermally oxidized silicon substrate had an rms roughness of 0.4 nm. 

Substrate surface roughness affects adatom mobility and hence thin film nucleation. This can result in changes to film morphology that affect the resistivity, particularly for very thin films. The increased surface roughness of the AlN compared to thermal SiO$_2$ could explain the increased sheet resistance of the films deposited on a buffer layer. Because the RRR values are relatively close to 1 (within 20\%), an increase in temperature-independent surface scattering could increase the resistivity while having a much smaller effect on RRR. We note that an increase in surface scattering with the AlN buffer layer is consistent with the observation that the effect grows smaller as the film thickness increases. In future work, we plan to explore approaches to improve the surface roughness of sputtered AlN and to determine its effect on the electrical properties of NbN and NbTiN films deposited on this buffer layer.

%We note that an increase in resistivity can be advantageous for devices based on kinetic inductance, as the kinetic inductivity scales linearly with the normal-state resistivity \cite{annunziata}. 

A key finding of this study is that $T_C$ of NbN and NbTiN deposited without substrate heating is largely insensitive to the texture of the AlN buffer layer. This indicates that, in this low temperature deposition regime, the improvement of $T_C$ associated with the use of an AlN buffer layer is not primarily due to lattice matching. We hypothesize that the benefit of the AlN buffer layer comes from inhibiting interfacial reactions such as oxygen scavenging by Nb and Ti from the underlying amorphous SiO$_2$ \cite{Angelkort,Filatova}. This hypothesis is consistent with the observation that the enhancement of $T_C$ associated with the buffer layer diminishes as the superconducting film thickness increases. In future work, additional characterization techniques such as transmission electron microscopy with chemical analysis or x-ray photoelectron spectroscopy with depth profiling could be used to test this hypothesis.

\section{Conclusions}

We have shown how the dominant texture of reactive DC sputtered AlN films can be changed between (100), (002), and (101) by varying the nitrogen gas concentration and the substrate temperature. When used as buffer layers for low-temperature deposition of NbN and NbTiN thin films, both (002)- and (101)-textured AlN produce similar improvements in the superconducting properties of 10 nm thick films, while the effect becomes much less pronounced for 120 nm films. These results demonstrate that, in the low-temperature polycrystalline regime studied here, effective buffering does not require the close lattice match associated with (002)-textured AlN.

More broadly, the results suggest that the mechanisms responsible for buffer-layer performance depend on the growth regime. For the films investigated in this work, interfacial effects appear to play a more important role than lattice matching. In contrast, lattice matching is key for high-temperature growth of epitaxial NbN and NbTiN films, where the crystallographic template strongly influences film structure and properties. Thus, while epitaxial growth may benefit from the good lattice match between (002) AlN and (111) NbN/NbTiN, our results demonstrate that, in the low temperature regime, AlN can function as an effective buffer layer even when that lattice match is absent. This enables greater flexibility in process optimization for polycrystalline superconducting nitride films, and it suggests that the benefits of an AlN buffer layer can be extended to other transition metal nitride superconductors that are not well lattice-matched to (002) AlN.

\vfill

\end{document}